%% file: main.tex
\documentclass{WileyMSP-template}
\usepackage[dvipsnames]{xcolor}
\usepackage{comment} % for making multiline comments
\usepackage[separate-uncertainty=true]{siunitx} % for SI units
\DeclareSIUnit[]{\pulses}{\ensuremath{\text{pulses}}}
\DeclareSIUnit[]{\pixel}{\ensuremath{\text{pixel}}}
\DeclareSIUnit[]{\ppx}{\ensuremath{\text{ppx}}}
\DeclareSIUnit\bar{bar}
\DeclareSIUnit{\molar}{M}
\DeclareSIUnit{\rpm}{rmp}
\DeclareSIUnit{\cells}{Cells}
\DeclareSIUnit{\chip}{Chip}
\DeclareSIUnit{\cpc}{\cells\per\chip}

\usepackage[version=4]{mhchem} 
\usepackage{placeins}
\usepackage{cleveref}
\usepackage{subcaption}
\usepackage{arydshln}

\usepackage[style=nature]{biblatex} %Imports biblatex package --> this makes the bibliography shorter & nicer
\usepackage{float} % to fix palcement issues --> only for supplementary section

\begin{document}
\setcounter{secnumdepth}{0}
\pagestyle{fancy}

\title{Multiphoton imaging at the single-pulse and single-nanomarker limit using harmonic nanoparticles in living cells}

\maketitle

\author{Moritz Domack\textit{$^{1,2}$}}
\author{Praghadhesh Thiagarajan\textit{$^{2,3}$}}
\author{Valentin Rosner\textit{$^{2,4}$}}
\author{Karsten K\"ompe\textit{$^{2,4}$}}
\author{Zsuzsanna Szaller\textit{$^{5}$}}
\author{Gabriella Dravecz\textit{$^{5}$}}
\author{Mirco Imlau\textit{$^{1,2}$}}
\author{Joost C. M. Holthuis\textit{$^{2,3}$}}
\author{Laura Vittadello\textit{$^{6*}$}}

% Dedication

\dedication{\textit{moritz.domack@uni-osnabrueck.de, praghadhesh.thiagarajan@uni-osnabrueck.de, rosner@uni-osnabrueck.de,  karsten.koempe@uni-osnabrueck.de, szaller.zsuzsanna@wigner.hu, dravecz.gabriella@wigner.hun-ren.hu, mirco.imlau@uni-osnabrueck.de, jholthuis@uni-osnabrueck.de, laura.vittadello@univ-smb.fr (+33 45009 6518)}}

% Affiliations: Please provide adacemic titles (Prof. or Dr.) for all authors where applicable, and include an institutional email address for all corresponding authors
\begin{affiliations}
\textit{$^{1}$} Department of Mathematics/Informatics/Physics, Osnabrück University, Barbarastraße 7, D-49076 Osnabrück, Germany\\
\textit{$^{2}$} Research Center for Cellular Nanoanalytics Osnabrück (CellNanOs), Osnabrück University, Barbarastraße 11, D-49076 Osnabrück, Germany\\
\textit{$^{3}$} Molecular Cell Biology Division, Osnabrück University, Barbarastraße 13, D-49076 Osnabrück, Germany\\
\textit{$^{4}$} Department of Biology/Chemistry, Osnabrück University, Barbarastraße 7, D-49076 Osnabrück, Germany  \\
\textit{$^{5}$} HUN-REN Wigner Research Centre for Physics, Institute for Solid State
Physics and Optics, Konkoly-Thege M. út 29-33, H-1121 Budapest, Hungary\\
\textit{$^{6}$} Université Savoie Mont Blanc, SYMME, F-74000 Annecy, France
\end{affiliations}

% Keywords: Please provide a minimum of three and a maximum of seven keywords, separated by commas


% Abstract should be written in the present tense and impersonal style (i.e., avoid we), and be at most 250 words long
%\linenumbers % start line numbers here
\begin{abstract}

Nonlinear optical microscopy enables nowadays deep-tissue imaging of dynamic cellular processes with high spatial resolution. However, conventional multiphoton approaches typically rely on high photon budgets ($\sim$\numrange{100}{1000} laser pulses per pixel) to generate sufficient signal. This can induce severe photodamage and impair cell viability. Here, we demonstrate that harmonic nanoparticles (HNPs) combined with a regeneratively amplified laser system enable second harmonic imaging at the fundamental single-pulse per pixel (\SI{1}{\ppx}) limit, reducing phototoxicity while maintaining significant signal-to-noise ratios (SNRs) up to \SI{600}{}. We systematically characterized SNR scaling across \SI{1}{\ppx} to \SI{100}{\ppx} on dried \ce{KNbO3} and \ce{LiNbO3} nanoparticles as well as HNPs internalized in living \textit{U2OS} cells. SNR scaling was observed to be linear with the number of pulses, while a quadratic scaling relation with the pulse energy has been observed. Even at the single-pulse-single-particle limit individual HNPs were resolved with SNRs ranging up to \SI{316}{}. Remarkably, in the \SI{1}{\ppx} condition we observed a reduction of cellular photodamage by two-fold, compared to more conventional multipulse exposures at \SI{100}{\ppx}. In addition, a pure three-photon damaging mechanism was identified in this case while at multipulse-experiments a mixed two- and three-photon process was observed. These results establish HNPs as robust nonlinear markers for photodamage-minimized multiphoton imaging, opening new avenues for long-term live-cell studies and deep-tissue biophotonics.
% state 05.11.26 ~264 words
\end{abstract}

\section{Introduction}
 
The nonlinear optical (also called multiphoton) microscope has fundamentally transformed modern biomedical imaging and material science. By leveraging on nonlinear matter interactions, it has become an indispensable tool for mapping the neuronal activity of living animals \cite{Fuhrmann2025}, even in freely moving ones \cite{Helmchen2001}, and continues to drive advancements in fields such as cancer research \cite{Gao2024}. This technology relies on nonlinear optical (NLO) effects, with Second Harmonic Generation (SHG) being one of the most exploited. While SHG microscopy exploit the intrinsic NLO properties of biological structures, the use of exogenous NLO-active nanomarkers offers an additional degree of versatility, yielding much stronger SHG signals \cite{Pantazis2010} and enabling the visualization and tracking of specific biological targets and processes. Crucially, progress on marker-based NLO microscopy relies heavily on the development of advanced nano\-markers having large two photons cross section, high photostability and biocompatibility. Harmonic nanoparticles (HNPs), made of inorganic non-centrosymmetric materials \cite{Riporto2023,Vittadello2025} such as \ce{LiNbO3} or \ce{KNbO3} gained much attention in this respect and are today recognized as a platform for NLO generation \cite{vittadello2021nir, Campargue2020} providing a signal inherently free from photobleaching and photoblinking \cite{Pantazis2010} while proven to be biocompatible \cite{Dubreil2017,Staedler2012}. 
Despite this favorable framework, efficient photon production is achieved using a pulsed laser in the femtosecond regime which can still pose a major challenge for long-term studies \cite{Picot2018,Lecoq2019}, 
due to enhanced photo-toxicity \cite{talone2021phototoxicity,konig1999pulse,debarre2014mitigating}.

Most commercial and custom made laser scanning multiphoton microscopes rely on Ti:Sapphire femtosecond laser source, typically offering a fixed repetition rate of $f=\SI{80}{\mega\Hz}$ and a maximum per pulse energy of $E_p \approx \SI{1}{\nano\J}$ at the sample position \cite{Karpf2024}. To minimize the photodamage with such systems, the established strategy is to perform high-speed imaging (i.e. reducing the pixel dwell time), thereby mitigating the accumulation of irreversible damage associated with prolonged exposure \cite{talone2021phototoxicity, Koester_1999}. However, reducing the local photon dose inherently compromises the signal-to-noise ratio (SNR) by decreasing the yield of detectable SHG photons. Resolving this optimization trade-off involves the use of laser with increased $E_p$ and reduced $f$ to minimize the cumulative effects due to the use of several pulses \cite{Gasparoli2020, Li2023, Vittadello2021M}. This necessitates a shift in the laser technology toward regenerative amplified systems. This framework is still only sparsely used even if it is highly advantageous \cite{Wang2011,Theer2003,Beaurepaire2001,Redlich2021, Jun2024}, as the emitted SHG intensity scales quadratically with $E_p$. Higher pulse energies generate stronger signals, potentially improving detection sensitivity while reducing the need for repeated laser exposure. 

Nevertheless, lowering the laser frequency provides no photoprotective benefit if the pixel dwell time is concurrently extended to increase the number of pulses per pixel ($N_{ppx}$) in a confocal microscope to compensate for a constrained photon budget. Under such adjustments, the cumulative energy dose remains invariant. To establish a rigorous and equitable framework for evaluating photothermal stress across disparate imaging conditions, $N_{ppx}$ must be systematically investigated which, despite its physical significance, is rarely tracked in the existing literature. 
Here, we introduce an alternative paradigm to mitigate the photodamage by systematically reducing $N_{ppx}$, scaling it down to ultimately operate at the fundamental physical limit where SHG is generated by a single laser pulse ($N_{ppx}=1$).
This regime has remained largely unaddressed, primarily owing to the severe detection bottleneck it imposes, requiring that either the endogenous tissue or the nanomarker emit a detectable signal under these conditions. This limitation can be overcome by leveraging the large nonlinear conversion efficiency offered by HNPs.

In this work, we demonstrate that tailoring the laser pulses number below standard values still produces an exploitable signal-to-noise ratio (SNR) capable of resolving target biological questions. Furthermore, this approach facilitates robust, detectable signal generation even under single-pulse excitation. A systematic evaluation of the system performances is conducted under varying excitation regimes, initially on dried HNPs (isolated and clustered) and subsequently with HNPs internalized by human cells in culture. 
By linking single femtosecond excitation events to a biological response evolving over minutes, the results are promising for multiscale temporal experiments.

\section{Results}

\subsection{SNR scaling and optimization in the low-pulse-number regime}
\label{txt:SNRscaling}
\begin{figure}[t!]
    \includegraphics[width=\linewidth]{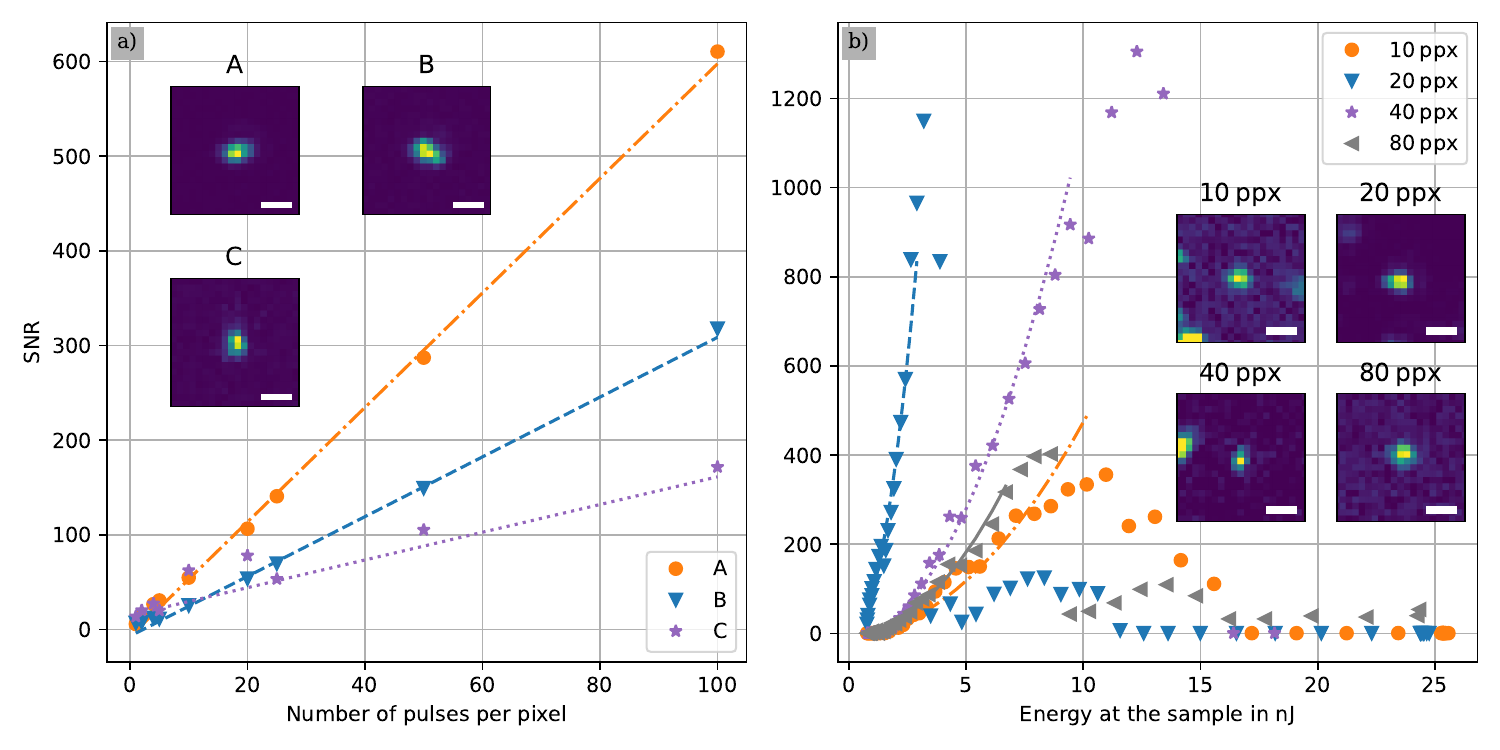} 
    \centering
    \caption{\textbf{a)} SNR of the SHG generated by HNP clusters as a function of number of pulses per pixel acquired, acquired at a fixed energy per pulse of \SI{0.545+-0.011}{\nano\J}. Clusters (A) and (B) were measured with identical microscope settings, whereas (C) demonstrates the effect of increased PMT voltage. The (A) and (B) SNR-scaling is described by a linear relationship (dotted lines), whereas this does not hold for (C). \textbf{b)} SNR of the SHG signal as a function of the laser pulse energy and the number of pulses. Analysis in log-log-space (cf. S3) confirms a quadratic scaling relation (dotted lines) consistent with the power-law dependence of SHG emission.
    The insets in each panel show the SHG emission from the corresponding region. The white scale bar corresponds to \SI{1}{\micro\m}.}
    \label{fig:photonbudget}  
\end{figure}

In this section, the signal-to-noise ratio (SNR) is evaluated using a laser scanning microscope (LSM) setup equipped with a regenerative amplified laser, which enables the tuning of the repetition rate and, consequently, the number of pulses per pixel during the laser scanning in the range $N_{ppx}$= 1-100. In the rest of the article this is also referred as 1 - \SI{100}{\ppx} (pulses per pixel). These values must be compared with the one that can be obtained via the conventional configuration operating at a fixed $f=\SI{80}{\mega\hertz}$ with pixel dwell time $t_{\text{dt}}$ ranging between $1\ \mu\text{s}$ and $10\ \mu\text{s}$. In this case, each scanning point is subject to a baseline of $N_{ppx}$ in the range 80 to 800. To evaluate the feasibility of the low-pulse-number regime, the initial study employs dried potassium niobate (KN) nanoclusters, considering their intrinsic NLO properties.
The results of this study is reported in \Cref{fig:photonbudget}a) obtained by keeping the energy per pulse ($E_p$) constant at a value of \SI{0.545+-0.011}{\nano\J}. Three different nanoclusters, identified as (A), (B) and (C) are shown as inset. The SNR ranges from 11 at $N_{ppx}=1$ to 600 at $N_{ppx}=100$, depending on the cluster and scales linearly with the number of pulses for cluster (A) and (B) as demonstrated by the coefficient of determination equal to $R^2_{(A)}=0.998, R^2_{(B)}=0.997$. (A) and (B) were acquired with the same photomultiplier (PMT) voltage value equal to \SI{350}{\V}. The SNR variability among (A) and (B) is ascribed to the crystal orientation relative to the incident polarization \cite{Kim2013} and to the material polydispersity (cf. Supplementary Fig.S2). Indeed, it is known the SHG from a single HNP scales with $I_\text{SHG}\propto d_\text{particle}^6$ \cite{Kim2013}. The result establish HNPs as a nonlinear nanomarker suitable for experiments with a reduced number of pulses without compromising signal quality. This result can be further optimized following several strategies. One consists in increasing the PMT voltage, thereby enhancing the detector photon sensitivity \cite{Ferrand2019}. Nanocluster (C) exemplarily shows this situation acquired with an increased PMT Voltage of \SI{500}{\V}. In this case a larger background noise and a non-linear amplification is present as $N_{ppx}$ rises. The linearity is lost $(R^2_{(C)}=0.907)$ and a significant deviation is visible above \SI{20}{\ppx} limiting the advantage of this strategy. 

Alternatively, SNR can be tuned to achieve enhanced performances by raising $E_p$ as dictated by the formula 
\begin{equation}
    I_\text{SHG} \propto I^2_\text{fund} \propto \left( \frac{E_p}{\tau A} \right)^2 \propto \left( \frac{<P>}{\tau f A} \right)^2
    \label{SHGscaling}
\end{equation}
  being $\tau$ the pulse duration, $A$ the beam area and $f$ the laser repetition rate \cite{Boyd2008}. This approach is very advantageous, due to the quadratic $E_p$ dependence, as visible in \Cref{fig:photonbudget}b). The fit in the logarithmic space (Figure S3) revealed the expected quadratic dependence (cf. Table S1) up to a threshold value, above which the SHG intensity decreases. The threshold value depends on the energy dose, e.g. it is the convolution of the contribution of $N_{ppx}$ and $E_p$. In these experiments, the threshold also depends on the crystal orientation relative to the incident polarization and on the HNP crystal size. This breakdown has already been observed in similar materials, such as \ce{BaTiO3}, and is likely to be associated with the loss of the centro-symmetic structure \cite{Voss2009, Kilin2020}. With this approach, attention must be paid to stay within the initial quadratic regime. Since conversion efficiency increases quadratically up to a threshold before dropping off due to optical damage, precautions are necessary to avoid the peak region, where a high measured signal may erroneously suggest optimal performance even after the nanoparticle has sustained structural damage.

 %%%% ----------------------------------- NEXT SUBSECTION -----------------------------------------------------------------------------------------------------------------
\subsection{Single pulse, single particle nonlinear imaging}
\label{chp:sgpsgp}

\begin{figure}[t]
    \centering
    \includegraphics[width=1\linewidth]{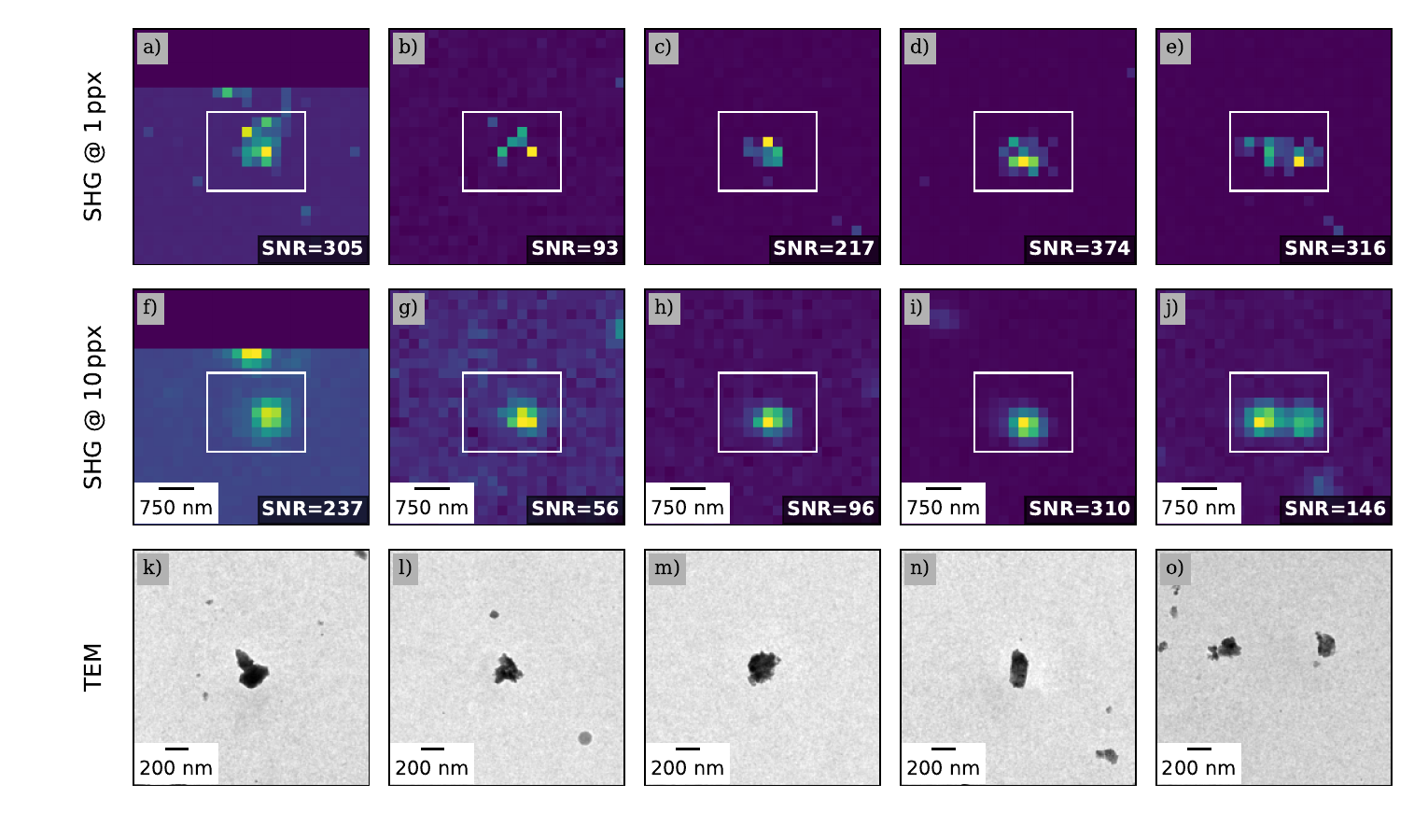}
    \caption{\textbf{a)- e)} display the SHG acquired on \ce{LiNbO3} nanoparticles via single pulse mode (\SI{1}{\ppx}), \textbf{f)-j)} show the respective same particle's SHG acquired with \SI{10}{\ppx} and \textbf{k)-o)} show the corresponding TEM pictures for each of the previous vertical image. The white box in the optical images \textbf{a)} to \textbf{j)} act as a guide to the eye and highlight the area in which the SNR were calculated.}
    \label{fig:IslandMeasurements}
\end{figure}

\Cref{fig:photonbudget} demonstrates the ability to engineer the SNR by tuning parameters like PMT voltage, $N_{ppx}$ and $E_{p}$. However this approach does not count for particle size or agglomeration, which significantly influence the maximum achievable SNR. To address this limitation, correlative NLO microscopy and TEM technique is applied on lithium niobate (LN) nanoparticles prepared by high-energy ball milling. LN nanoparticles were deposited on a custom made TEM grid, enabling the correlation of the NLO properties with their morphological characteristics. The result is visible in \Cref{fig:IslandMeasurements}.\\
\Cref{fig:IslandMeasurements} a) - e) shows the recorded SHG signal in single pulse per pixel mode. The TEM images k) - o) in the bottom row display the respective HNP from above. The SHG signal was acquired at the exemplary $\lambda_\text{SHG} = \SI{500}{\nano\m}$ upon stimulation at $\lambda_{fun} = \SI{1000}{\nano\m}$ and $E_p=\SI{1.98}{\nano\J}$ being almost the maximum usable energy value, before risking TEM substrate breakdown. PMT settings are identical across all images. The SNR, measured at the maximum pixel value, ranges from \SI{93}{} to \SI{316}{}. For comparison in \Cref{fig:IslandMeasurements} f) to j), the HNP's SHG output is shown for the case $N_{ppx}=10$. The SNR of these multi-pulse images is on the same order of magnitude as that of the imaged single-pulse images, but tends to be lower. The results evidence that with appropriate settings, the SNR in single pulse mode can be tuned to be higher that the one of $N_{ppx}=10$ .
In addition, the results demonstrate that the SHG signal observed at $N_{ppx}=1$ does not arise from the possible coherent summation of weak SHG signals from multiple HNPs. Instead, each nanoparticle emits sufficiently to be detected individually, ruling out particle agglomeration as the source of the high SNR visible on \Cref{fig:photonbudget}. SNR fluctuations reflect the influence of the relative orientation between the fundamental light polarization and the HNP crystal axes, given that the HNP exhibit a similar volume.  A comparison between the single pulse per pixel mode (\Cref{fig:IslandMeasurements} a)- e)) and the ten pulses per pixel mode (\Cref{fig:IslandMeasurements} f)- g)) reveals that the latter yields images with enhanced structural definition. This is because SHG images obtained at $N_{ppx}=1$ are more sensitive to potential pulse-to-pulse intensity instability, a factor which is mitigated when using multiple pulses.
Nevertheless, the results demonstrate that there is no significant information degradation, as the same NP could be identified at both $N_{ppx}=1$ and 10.\\

\begin{figure}
    \centering
    \includegraphics[width=1\linewidth]{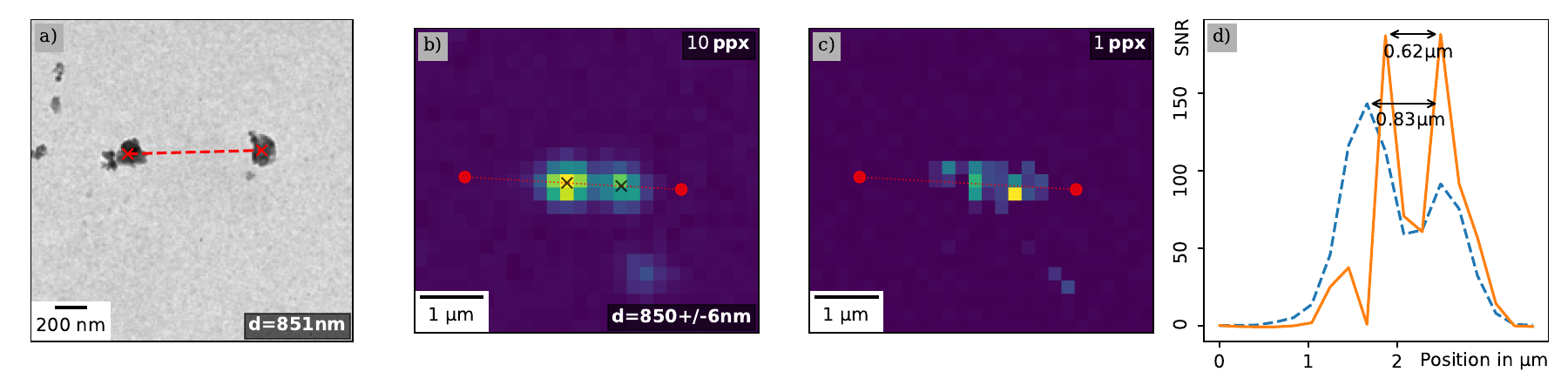}
    \caption{These figures show a detailed analysis on the HNPs already shown in \Cref{fig:IslandMeasurements} e), j) and o). \textbf{a)} Depicts the two HNPs in the TEM. The red crosses denotes the HNP's center of masses. In \textbf{b)} the corresponding SHG responses at \SI{10}{\ppx} is reported along with the 2D-gaussian-fitted maxima, denoted by the black crosses. The apparent distance between these two signal maxima is reported in the lower right box. The distance between the two HNPs deviates by less than \SI{0.2}{\percent} from the distance measured by the TEM. \textbf{c)} The same HNPs are shown for the \SI{1}{\ppx} imaging mode. \textbf{d)} Depicts their cross section profile along the red, dotted line shown in b),c) for \SI{10}{\ppx} in dashed blue and for \SI{1}{\ppx} image in solid orange. It can be seen that at least \SI{2}{} pixels are separating the maxima.}
    \label{fig:dualHNP}
\end{figure}

To further access the optical resolving capability of the technique, the case shown in \Cref{fig:IslandMeasurements} e), j), and o) involving two HNPs in close proximity, is examined in greater detail. The two NPs are separated by \SI{851}{\nano\m} as visible in \Cref{fig:dualHNP} a) (center of mass, red crosses). This distance is greater than the optical resolution equal to $r = \frac{0.61\lambda_{fund.}}{1.31 NA}= 388 nm$ \cite{cox2004practical} and the system should be able to resolve the objects. The SHG signal is studied along the red cross section visible in \Cref{fig:dualHNP} b). The black crosses mark the position of the two SHG maxima. The values of the SHG for $N_{ppx}=10$ and 1 are plotted in \Cref{fig:dualHNP} b), c) respectively. A comparison of the 2D line profiles along the red dotted line is shown in \Cref{fig:dualHNP} d) (solid, orange and dashed, blue, respectively). In both cases, the maxima are clearly separated by a minimum of two pixels, which allows the distinction between the two nanoparticles. Nevertheless, the $N_{ppx}=10$ measured a distance near the real one with less than \SI{0.2}{\percent} deviation.

 %%%% ----------------------------------- NEXT SUBSECTION -----------------------------------------------------------------------------------------------------------------

\subsection{Imaging of HNPs inside living cells}

\begin{figure}[h!]
    \centering
    \includegraphics[width=\linewidth]{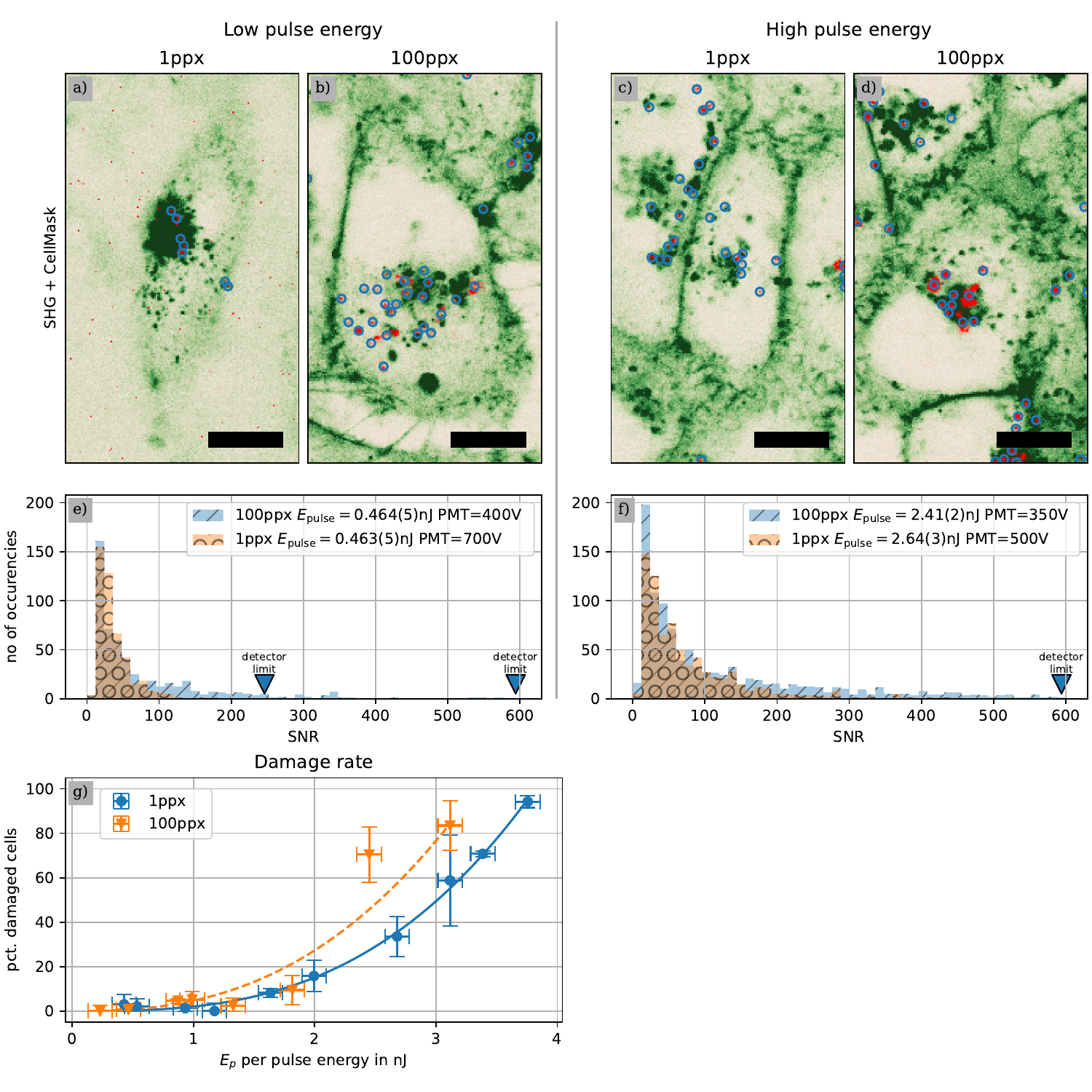}
    \caption{The panels \textbf{a)- d)} show a representative cell from the datasets, recorded at \SI{1}{\ppx} and \SI{100}{\ppx} in the low-pulse-energy regime of approximately \SI{0.46}{\nano\J} (a, b) and the high-pulse-energy regime of \SI{2.5}{\nano\J} (c, d). In these images, green indicates the CellMask stain, red represents the SHG signal, and blue circles highlight the regions where HNPs were detected. Scale bars: \SI{10}{\micro\m}. The two histograms below \textbf{e}) and \textbf{f}) compare the number of detected particles at a given SNR at for the different $N_{ppx}$ conditions. The orange, circled bar plot denotes the data for $N_{ppx}=1$ , the blue hatched bars for $N_{ppx}=100$. \textbf{g}) Percentage of damaged cells as a function of the pulse energy at \SI{1}{\ppx} (blue) and \SI{100}{\ppx} (orange). The solid and dashed line represent the nonlinear fits according to \Cref{eq:damageRate}. From these fits the degree of nonlinear photodamage were determined to be $\mu_{\SI{1}{ppx}}=\SI{2.9+-0.2}{}$ and $\mu_{\SI{100}{ppx}}=\SI{2.5+-0.2}{}$.}
    \label{fig:comb_bioAppl_hist}
\end{figure}

% Don't delete this comment: DATA from 260716, 260807, 260909, 260910%
We next investigated the SNR of HNPs following their internalization by living cells in the \SI{1}{\ppx} configuration as a function of $E_p$. These results were directly compared to the more commonly used higher $N_{ppx}$ regime while simultaneously quantifying the photodamage induced during nonlinear imaging. 
Therefore, we fed GFP-coated HNPs to to human osteosarcoma \textit{U2OS} cells in culture, cf. Materials and Methods. The GFP coating here served to locate the internalized HNPs without using the pulsed laser and hence not compromise the subsequent photodamage study. After the cells internalized the HNPs over a period of \SI{24}{\hour} (cf. Figure S6), they were labeled with CellMask and visualized by fluorescence microscopy. Additionally, Phalloidin was used as a membrane impermeable cortical actin-staining dye as a means to assess cellular integrity in a highly sensitive manner \cite{Fenteany_2000}. 
\Cref{fig:comb_bioAppl_hist} a) to d) show one exemplary cell acquired at $N_{ppx}=1$ and 100 for two exemplary pulse energies of $E_p =\SI{0.46}{\nano\joule}$ and $E_p =\SI{2.41}{\nano\joule}$. SHG produced by KN HNPs is depicted in red while green represents the used CellMask. Detected HNPs, identified solely from the SHG channel using intensity and size thresholds, are highlighted by blue circles in the figure, cf. Materials and Methods. Histograms in \Cref{fig:comb_bioAppl_hist} e) and f) show the corresponding frequency of HNPs detection events as a function of their SNR for all four experimental conditions. The results show that the \SI{1}{\ppx} configuration can still be successfully used for NLO imaging in a complex environment as the majority of the \SI{1}{\ppx} SHG events reach a SNR above \SI{20}{} in both the low and high pulse energy configurations. Notably, the high SNR was achieved by exploiting non-resonant SHG emission \cite{Vittadello2021M,Campargue2020}. The SHG was tuned to \SI{475}{\nano\m}, a spectral region isolated from the emission band of GFP (\SI{494}{\nano\m} - \SI{538}{\nano\m}), CellMask (\SI{570}{\nano\m} - \SI{640}{\nano\m}) and Phalloidin (\SI{650}{\nano\m} - \SI{750}{\nano\m}) (c.f. Figure S8). Although shifting the SHG emission to shorter wavelengths would further increase spectral separation, doing so would require excitation closer to the damage threshold, moving away from the NIR-I biological window \cite{Weissleder_2001, Huang2022}. Finally, a narrow \SI{10}{\nano\m} bandpass filter enabled efficient SHG collection while suppressing background noise photons.
The low pulse energy, single pulse detection yielded a similar HNP event counts compared to the  \SI{100}{\ppx} regime, with only a \SI{18}{\percent} reduction in detected events across identically prepared samples. Nevertheless, it must be mentioned that larger SNR events are detected for $N_{ppx} =\SI{100}{\ppx}$ compared to \SI{1}{\ppx}. The figure also shows that less PMT amplification is required to image at these elevated pulse numbers. In the single pulse configuration, the PMT noise floor and the PMT nonlineary evidenced in \Cref{fig:photonbudget} a) limits the maximum SNR to \SI{246}{}, opposed to the achievable SNR of \SI{594}{} in \SI{100}{\ppx} mode.

Tripling the pulse energy to approximately \SI{2.5}{\nano\J} enhances the SNR in both regimes, cf. \Cref{fig:comb_bioAppl_hist} f). As the SHG increases nonlinearly with $E_p$, (\Cref{fig:photonbudget} b)), this allowed decreasing the PMT voltage, compared to the lower pulse energy case, especially for the \SI{1}{\ppx} measurement by \SI{29}{\percent}. Altogether it is resulting in the same noise floor across both high pulse energy-conditions. The SNR distribution of the \SI{1}{\ppx} measurement is broader, exceeding that of the low pulse energy but remains narrower than the corresponding \SI{100}{\ppx} regime.\\

Increasing the pulse energy and also $N_{ppx}$ seems to be effective for improving the SNR. However, this strategy is limited by increased photodamage, as evidenced by phalloidin staining. For details c.f. Materials and Methods and Figure S7. \Cref{fig:comb_bioAppl_hist} g) depicts the percentage of damaged cells as a function of pulse energy in both the \SI{1}{\ppx} (blue, dots) and \SI{100}{\ppx} (orange, triangles) case. For the LSM technique, the photodamage threshold $(R)$ is observed to follow the relationship \cite{Hopt2001, konig1999pulse, talone2021phototoxicity}:
\begin{equation}
    R \propto \frac{t_{dt} <P>^{\mu}}{f^{\mu-1}} \propto t_{dt} f E_p^\mu \propto N_{ppx} E_p^\mu
    \label{eq:damageRate}
\end{equation}
with $<P>$ the average laser power, $f$ the laser frequency, $t_{dt}$ the pixel dwell time equal to $t_{dt}=N_{ppx}/f$, with ${N_{ppx}}$ the number of pulses per scanning point and $E_p$ the energy per pulse. $\mu$ is the degree of nonlinearity, where $\mu=$ \SI{1}{}, \SI{2}{} or \SI{3}{} indicates a linear (thermal), two- and three-photon (nonlinear) damaging process. This $R$ value is proportional to the measured percentage of damaged cells, due to a sufficiently large dataset. According to \cref{eq:damageRate}, both data set in \Cref{fig:comb_bioAppl_hist} g) show a nonlinear increase with $E_p$ having a degree of nonlinearity of $\mu=\SI{2.9+-.2}{}$ at \SI{1}{\ppx} (solid line) and \SI{2.5+-.2}{} for \SI{100}{\ppx} (dashed line). The fitted prefactors are equal to  $A_{1ppx}=\SI{2.0 \pm0.50}{} $ and $A_{100ppx}=\SI{4.6 \pm0.9}{} $. The scaling behavior indicates a three-photon process in single pulse mode, whereas a lower order nonlinearity is observed at \SI{100}{\ppx}. This difference resulted in a \SI{2.1}{}-fold increase of damaged cell fraction comparing the \SI{100}{\ppx} regime relative to the single pulse measurement for high pulse energies at \SI{2.5}{\nano\J}.\\

\FloatBarrier

\section{Discussion}

By combining a regeneratively amplified laser source with harmonic nanoparticles, we demonstrate the feasibility of NLO microscopy using a reduced number of pulses per pixel, pushing the technique down to the single-pulse limit ($N_{ppx}=1$). This establishes HNPs as exceptionally robust and efficient nonlinear markers, particularly advantageous for demanding applications such as deep-tissue imaging or bioimaging protocols requiring absolute minimization of photodamage under severe illumination constraints. 
For a given nanoparticle and wavelength, the most effective way to optimize the SNR appears to be the fine tuning of $E_p$, ensuring the quadratic increase of the SHG and subsequently of the SNR. While the absolute SNR is contingent upon the specific experimental settings, the HNP composition plays also a central role. For instance, the NLO coefficients of \ce{LiNbO3} exceeds that of the \ce{KNbO3} utilized here. It is fundamental to choose the correct material structure for such studies, in order to optimize the SNR.
While our proof of concept is achieved at $\lambda_{\text{fund}} = 1000\text{ nm}$, longer excitation wavelengths around $1700\text{ nm}$ are known to be beneficial for in-vivo studies \cite{Smith2009, Huang2022}. HNPs are known to function continuously up to $2200\text{ nm}$ \cite{vittadello2021nir}, allowing to extend these results to longer wavelengths. However, previous studies suggest a SHG efficiency decreases by approximately $16\%$ as the excitation wavelength increases \cite{Riporto2019}, which could potentially impede the desired spectral extension. Nevertheless, this performance degradation can be largely counteracted through pulse energy ($E_p$) optimization, owing to the quadratic dependence. 
Finally, we would like to highlight that further SNR enhancement can be achieved via an unexplored avenue: tuning the laser polarization to align with the most favored nonlinear axis of the HNP \cite{Hsieh_2010, Kim2013}.

HNPs internalized within cells exhibit SNRs comparable to those observed in dried nanoparticles. In addition, at \SI{1}{\ppx}, the number of detectable HNPs remained similar compared to the \SI{100}{\ppx} mode. This robustness is notable, as biological environments typically degrade SNR due to autofluorescence background \cite{monici2005cell} and scattering from endogenous structures or the buffer \cite{Pantazis2010}, opening the way for future use of such low number of pulses also in more complex environments, such as tissue. 
The $E_p$ at which the photodamage occurs align well with literature reports, setting this value in the range from 0.1 to a few \si{\nano\J} \cite{Nan2006, konig1999pulse}, depending on the sensitivity of the photodamage readout. The degree of nonlinearity $\mu_{\SI{1}{\ppx}}=\SI{2.9\pm0.2}{}$ indicates that the photodamage is driven by a pure three-photon (3P) absorption process. This occurs at an effective absorption wavelength of $\frac{\SI{950}{\nano\m}}{3}=\SI{317}{\nano\m}$ which coincides with the known absorption bands of several cellular components \cite{konig1999pulse}. The presence of a pure 3P mechanisms represents a distinct advantage over earlier studies, which typically observe competing two- and three-photon contributions, which precludes the systematic isolation and independent study of each mechanism.  In contrast, for the $N_{ppx}=100$ case we measure $\mu_{{\SI{100}{\ppx}}}=\SI{2.5\pm0.2}{}$ which is interpreted as a mixed regime of a two- and three-photons driven photodamage \cite{Fu_2006, Hopt2001}. In this case two absorption wavelengths need to be considered, the one at \SI{317}{\nano\m} already cited, but also $\frac{\SI{950}{\nano\m}}{2}=\SI{475}{\nano\m}$.
This interpretation indicates that, at the investigated wavelength, mitigating the cumulative effects of multiple pulses not only reduces photodamage but also establishes a more controlled imaging regime. Indeed, probing a cellular systems with tailored pulse trains provides a deeper insight into the mechanisms of photodamage.

Furthermore, we note that \Cref{eq:damageRate} predicts a 100-fold enhancement in the percentage of damaged cells between $N_{ppx} = 1$ and 100. However, this dramatic increase is not reflected in \Cref{fig:comb_bioAppl_hist}c. Instead, we measure a ratio of $A_{ppx}=A_{\SI{100}{\ppx}} / A_{\SI{1}{\ppx}}= \SI{2.3 \pm 0.7}{}$. Furthermore, the degree of nonlinearity appears dependent on $N_{ppx}$, contradicting our results.
We therefore propose a refined model that better accounts for our experimental conditions and more rationally incorporates previous findings. Specifically, cumulative effects are restricted to the second-order process, thereby enabling the clear disentanglement of two- and three-photon contributions:
\begin{equation}
    R = c_{2} N_{ppx} E^2_p + c_{3}\cdot E^3_p
    \label{eq:damageRateWeProposed}
\end{equation}
The damage rate includes a second order nonlinear process $E^2_p$ along with a third order nonlinear process $E^3_p$ together with constants $c_{2}$ and $c_{3}$ describing the magnitude of these processes. Re-fitting the data with our proposed \Cref{eq:damageRateWeProposed} we find the second order term vanishing for the \SI{1}{\ppx} while for \SI{100}{\ppx} it is equal to $c_{2,\SI{100}{\ppx}} = \SI{0.03 \pm 0.02}{} $. Meanwhile the $c_{3}$ values are constant within the error bars $c_{3,\SI{1}{\ppx}}=\SI{1.7+-.3}{}$, $c_{3,\SI{100}{\ppx}}=\SI{1.9+-.7}{}$.\\

These findings position HNP-assisted, regeneratively amplified based NLO microscopy at a fundamental technological frontier. Operating at physical limits of coherent parametric conversion (\SI{1}{\ppx}), where single pulse dictates SHG efficiency, these results lay the groundwork for femtosecond-resolved NLO imaging designed to capture spatially resolved ultrafast dynamic processes.
This temporal dimension holds profound significance for deep-tissue biophotonics, where optical scattering and tissue autofluorescence traditionally degrade image fidelity. By exploiting distinct temporal signatures between NLO and fluorescence, time-gated strategies could offer a robust framework to selectively isolate these two effects. Consequently, this approach would enhance the SNR, unlocking new horizons for high-resolution functional imaging in complex, highly scattering biological samples, such as living cells and tissue.

\section{Materials and Methods}
\begin{figure}
  \includegraphics[width=0.5\linewidth]{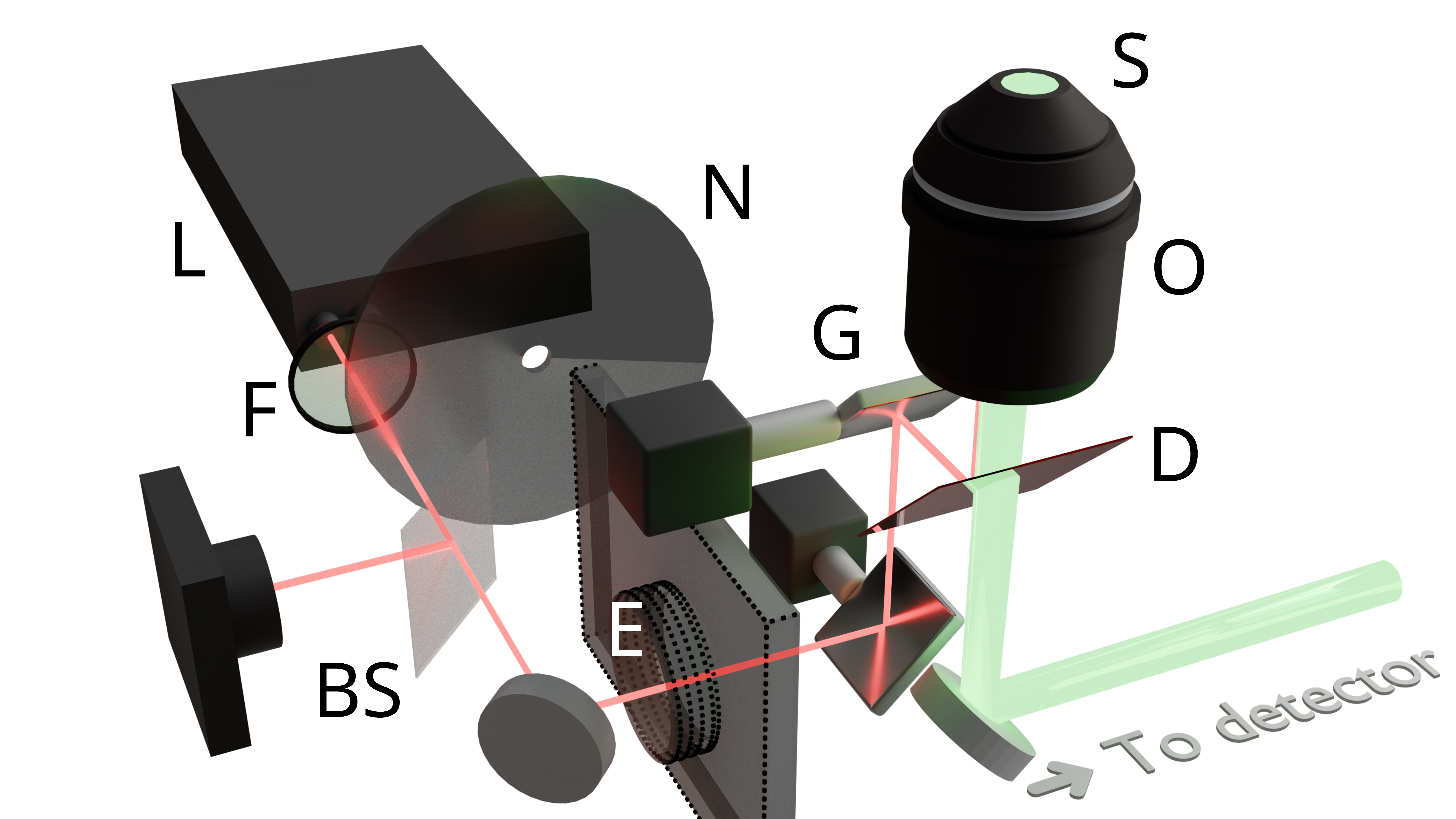}
  \centering
  \caption{Sketch of the laser scanning configuration. The laser source \textbf{L} is the TWIN-OPA pumped by an PHAROS laser source (not shown). The beam is spectrally filtered \textbf{F} before passing a rotatable, continuous, variable neutral density filter wheel \textbf{N}. A calibrated beam sampler \textbf{BS} monitors the current laser power, that is inserted in the inverted microscopy frame via the entry port \textbf{E}. Internally (simplified) a galvo scanner pair \textbf{G} moves the laser beam being reflected on a dichroic mirror \textbf{D} into the objective \textbf{O}. The laser illumines the sample, sitting at position \textbf{S}. SHG light is captured in Epi-geometry by the same objective \textbf{O} and passes due to it's large wavelength shift the dichroic mirror \textbf{D} to enter the PMT detector unit (not shown here).}
  \label{fig:setup}
\end{figure}

\threesubsection{Multiphoton Microscope}\label{txt:expMultiphotonMicroscope}\\
The experimental setup combines a confocal laser scanning microscope (FV3000, OLYMPUS EUROPA SE \& CO. KG) with a regeneratively amplified high-power femtosecond (fs) laser system, as visible in \Cref{fig:setup}.

The laser source is a regeneratively amplified diode pumped Yb:KGW laser (Pharos-HE-20, Light Conversion Inc.), generating sub-picosecond pulses ($\sim$ \SI{260}{\femto\s}) at a center wavelength of \SI{1030}{\nano\m} (not shown in the sketch). A modified resonator design delivers a maximum average output power of \SI{20}{\W}, corresponding to pulse energies of \SI{20}{\micro\J} at a pulse repetition rate of \SI{1}{\mega\Hz}. The pulse repetition rate is tunable in the range \SI{1}{\kilo\Hz} to \SI{1000}{\kilo\Hz}.
The laser pumps an Optical Parametric Amplifier (OPA; Orpheus-Twins, Light conversion Inc.), a fully automatized, two-stage, non-collinear device enabling the wavelength conversion in the range from \SI{640}{\nano\m} to \SI{2630}{\nano\m} (L). The repetition rate can be tuned in the same range already described for the pump laser. After a beam sampler (BS), the laser is redirected to the microscope scanning unit (E). Care is taken to suppress residual output of the OPA in the visible spectral range (e.g., the second harmonic of the pump light) by using appropriate band-pass (Light Conversion, HRs 755-\SI{1030}{\nano\m}) and long-pass (Thorlabs, FELH0750) filters (F) along the beam path. Laser intensity at the sample was controlled via an automated \cite{toschke2024open} neutral density filter wheel (N) (Thorlabs, NE20 A, OD 2.0), after the OPA, cf. \Cref{fig:setup}.

The microscope is equipped with five continuous-wave optically pumped semiconductor lasers (405, 445, 488, 561 and \SI{640}{\nano\m}). Dichroic mirrors in the scanning unit deflect the fs-laser collinearly and simultaneously with the continuous lasers towards the galvo scanner (G). The lasers are then redirected to a 60x water immersed objective (O) (UPLSAPO 60x NA 1.2, Olympus) having a custom coating that allows the light transmission in the visible and in the infrared regime. Photomultiplier tubes (PMTs) detect the light produced by the sample in reflection geometry, behind a dicrotic mirror (D) separating the excitation from the emission.
Average laser power was measured at the sample position using a power meter integrated into a microscopy slide (Thorlabs, S175C). This enabled calculation of the total transmission efficiency from the microscope input port (power measurement at laser input via an Ophir power meter, 2A-v1-vyc). At \SI{1000}{\nano\m}, the transmission efficiency was \SI{7.74+-0.16}{\percent}. During imaging, power was monitored using a calibrated beam sampler at the microscope entry point to calculate the power at the sample's position.\\
As the laser's repetition rate ($f$) is tunable, the number of pulses per pixel ($N_{ppx}$) during the imaging can be adjusted by changing the microscope's pixel dwell time ($t_{dt}$). The relationship $t_{dt} \cdot f = N_{ppx}$ describes the number of pulses per pixel as a function of $f$ and the pixel-dwell-time \cite{Lefort2017}. To prevent imaging artifacts, $N_{ppx}$ was maintained to be at least one to illuminate every scanning point with one pulse before the scanning moves to the next position.

\threesubsection{Preparation \ce{KNbO3} Harmonic Nanoparticles}\\
The solvothermal synthesis of KN-HNPs was performed according to a previously reported procedure \cite{Vittadello2025}. Orthorhombic $T\text{-}Nb_2O_5$ (5\,mmol, H. C. Starck) and KOH (110\,mmol, Merck) were dispersed in 20\,mL of triethylene glycol and stirred in a PTFE-lined autoclave (Berghof digestecTM DAB-2, 40\,mL). The vessel was sealed and heated to 200$\,^\circ$C for 96 h using a heating block (Berghof digestec\textsuperscript{TM} DAH). After cooling to room temperature, the resulting product was collected by centrifugation and washed twice with water and once with ethanol, followed by a washing step at \SI{60}{\degree\C} with \SI{15}{\percent} \ce{H2O2}. Finally, the product was dried under vacuum at 80$\,^\circ$C.

Powder X-ray diffraction measurements were performed on a Panalytical Empyrean diffractometer equipped with Cu K$_{\alpha}$ radiation and a BBHD mirror. The beam geometry was defined by 0.04\,rad Soller slits, a 4\,mm mask, 1/2$^{\circ}$ anti scatter slits and a 1/8$^{\circ}$ divergence slit. The diffraction patterns were recorded in a 2$\theta$ range of 5–78$^{\circ}$ with a step size of 0.026$^{\circ}$. The reflections were assigned to orthorhombic KNbO$_3$ (ICSD 9533). Rietveld refinement in Profex \cite{Doebelin2015Profex} based on this structure model yielded an average crystallite size of \SI{79.5\pm2.4}{\nano\m}. The corresponding diffraction pattern and Rietveld refinement are provided in Figure S1.
The average hydrodynamic diameter is \SI{120,7}{\nano\m}, c.f. Figure S2.

\threesubsection{Signal to Noise Ratio as a Function of Photon Budget}\\
Some of the \ce{KNbO3}-HNPs from the previous step were then dispersed in absolute ethanol by vortex mixing along with sonication. A \SI{1}{\micro\l} aliquot was pipetted on a microscopy slide, dried at room temperature, and then covered with a glass coverslip.\\
SHG emission as a function of the pulse energies (e.g., \Cref{fig:photonbudget} b), was measured by acquiring sequential images of the same sample while varying the neutral filter wheel positions. The repetition rate was fixed to \SI{1}{\mega\Hz} and the pixel dwell time was varied between \SI{10}{\micro\s} to \SI{80}{\micro\s} resulting in \SI{10}{\ppx} to \SI{80}{\ppx}. A calibrated beam sampler continuously monitored the fundamental beam power at the sample position, as described above.\\
For measurements in function of the pulse number, a constant pixel dwell time of \SI{100}{\micro\s} was used with a variable repetition ranging from \SI{1}{\kilo\Hz} to \SI{1}{\mega\Hz}. The repetition rate change induces a proportional change in the average power, maintaining constant pulse energy at \SI{0.545+-0.011}{\nano\J}.\\
The SNR was calculated as the ratio of the second harmonic signal ($I_{SHG}$) to the standard deviation ($\sigma_{B}$) of the background noise $\mathrm{SNR}=\frac{I_{SHG}}{\sigma_{B}}$. Photon intensities $S_{SHG}$ were assumed to be proportional to the recorded signal intensities ($S_{SHG}\propto I_{SHG}, S_{B}\propto I_{B}$) offset by a mean background signal $\bar{S}_B$. This simplifies the calculation of the SNR to $(\mathrm{SNR}=(S_{SHG}-\bar{S}_B)/\sigma(S_{B}))$.
The $S_{SHG}$ is the maximal pixel value within a small region around an emitting particle. Background signals were extracted from the same image where no SHG was detected in the SHG channel and no particle-shaped objects were visible in the \SI{640}{\nano\m} transmission channel. The standard deviation of the background signal $\sigma(S_{B})$ was computed across the extracted background area via \texttt{numpy.std()} for each scanned parameter.\\

\threesubsection{Single Pulse, Single Particle Measurement}\\ % data locator TIGER: pC431 (01.07.25)

For this study \ce{LiNbO3} nanoparticles were prepared via high-energy ball-milling from a magnesium-doped lithium niobate single crystal (6.5 mol$\%$ MgO in the melt, grown from congruent melting composition) \cite{Kocsor2019, vittadello2021nir}.
A dispersion of these HNPs was prepared in absolute Ethanol at a final concentration of \SI{10}{\micro\g\per\milli\l} and mixed by vortexing and sonication for approximately \SI{10}{\min}. To \SI{20}{\micro\l} of the HNP solution, \SI{20}{\micro\l} FluoSpheres (Thermo Fisher Scientific Inc, F8801, ex/em. 580/605, \SI{100}{\nano\m}) already dispersed in absolute ethanol (1/10,000 $(v/v)$) were added, followed by additional via vortexing and sonication. % data/protocol identifier: pC424 (27.06.25)
The FluoSpheres served as fiducial markers for correlative alignment between TEM and the optical image from the TIGER microscope. A \SI{4}{\micro\l} aliquot of the HNP-FluoSphere solution was placed on an in-house created TEM-grid. The TEM grid's structure (bottom to top) consisted of a copper finder mesh (Plano GmbH, 300 mesh, 25x25 fields), a formvar film, and the sample (HNPs and FluoSpheres). After sample deposition, the grid was dried in a vacuum desiccator (\SI{0.6}{\bar}, room temperature) overnight. The formvar film was custom-made without a conductive carbon coating to ensure compatibility with high power laser microscopy techniques \cite{Last2023}.
Nonlinear images for the single pulse characterization ($N_{ppx}=1$) were acquired with a pixel dwell time of $t_{dt} = \SI{2}{\micro\s}$ and a laser repetition rate of $f=\SI{500}{\kilo\Hz}$\ resulting in the desired \SI{1}{\ppx}. The laser wavelength was set to $\lambda_\text{fun}=\SI{1000}{\nano\m}$, with an average power of \SI{0.992}{\milli\W} at the sample position.

Transmission electron microscopy (TEM) images were acquired using a JOEL JEM-2100Plus TEM at \SI{200}{\kilo\V}. Correlative light and the electron microscopy (CLEM) alignment was performed using the ec-CLEMv2-plugin \cite{paul2017ec} in the Icy image analysis suite \cite{de2012icy}. FluoSpheres provided an easily detectable fluorescence signal at \SI{605}{\nano\m} in the optical microscope and were readily identifiable in TEM due to their characteristic round shape, cf. Figure S4.

\threesubsection{Preparation of GFP-coated \ce{SiO2}-\ce{KNbO3}-HNPs}\\
HNPs were coated with a thin silica shell, followed by unspecific binding of GFP to their surface. First, \SI{100}{\milli\g} KN HNPs were dispersed in \SI{9.45}{\milli\l} absolute ethanol via sonication. Under strong stirring at \SI{50}{\degree\C}, \SI{945}{\micro\l} ammonium hydroxide (\ce{NH4OH}, Gr\"ussing, \SI{32}{\percent}\textit{wt.}), and \SI{25}{\micro\l} of tetraethyl orthosilicate (Merck, \SI{100}{\percent}) were added. After \SI{24}{\hour} of incubation in a reflux apparatus, the silica-coated HNPs were purified via four washing steps with \SI{20}{\milli\l} of ethanol, followed by centrifugation at \SI{3200}{\g} for \SI{12}{\min}. The final product was diluted to \SI{100}{\milli\g\per\ml} in ethanol for storage.\\
The GFP outer shell was unspecifically bound to the \ce{SiO2}-HNPs by first washing \SI{7.8}{\micro\l} of the \ce{SiO2}-HNP solution with \SI{1}{\milli\l} MilliQ, followed by \SI{100}{\micro\l} and \SI{200}{\micro\l} BSA (\SI{10}{\milli\g\per\milli\l} Bovine Serum Albumin Fraction V in HBS buffer) each step was followed by centrifugation at \SI{3200}{\g} for \SI{5}{\min}. Then the supernatant was replaced with \SI{200}{\micro\l} of fresh BSA buffer followed by the addition of \SI{10}{\micro\l} H6-meGFP (\SI{155}{\micro\molar}, \textit{pET28b}). The solution was vortexed and incubated in a shaking incubator at \SI{600}{\rpm} over night. The following day, the reaction mixture was cleaned by washing three times with \SI{1}{\milli\l} HBS buffer solution, each step followed by centrifugation at \SI{3200}{\g} for \SI{5}{\min}. Finally, the supernatant was removed, and the GFP-\ce{SiO2}-\ce{KNbO3}-HNPs were stored moist at \SI{4}{\degree\C}. GFP binding was performed fresh for every experimental day.

\threesubsection{Cellular uptake of GFP-coated HNPs}\\
To assess cellular damage and SNR, wild-type \textit{U2OS} cells were seeded at a density of \SI{80000}{\cpc} on \SI{25}{\milli\m} round coverslips. After approximately \SI{24}{\hour} of incubation, \SI{2.5}{\micro\g} of GFP-\ce{SiO2}-\ce{KNbO3}-HNPs (prepared as described above) were added on top along with fresh media. Following another \SI{24}{\hour} of incubation, the cells were imaged. The cells took up the HNPs within the \SI{24}{\hour}, cf. Figure S6. Prior to imaging, the cells were washed two times with \SI{1}{\milli\l} PBS and incubated for \SI{10}{\min} with \SI{5}{\micro\g\per\milli\l} \textit{CellMask Orange} plasma membrane stain (C10045, ThermoFisher Scientific) in \SI{1}{\milli\l} OptiMEM media (Thermo Fisher), as per the manufacturer's protocol \cite{CellMaskUserGuide}. Cellular damage was assessed by adding \SI{1}{\nano\l} \textit{Phalloidin} (Actin Lightning iFluor 647 Phalloidin Conjugate, 22719, AAT Bioquest) to \SI{500}{\micro\l} imaging buffer (\SI{1}{\milli\l} PBS with \SI{1}{\percent} BSA), following the manufacturer protocol \cite{phalloidinUserGuide}, after three washes with \SI{1}{\milli\l} PBS. During imaging, the HNP focal plane was fixed by maximizing the GFP signal emitted from the internalized GFP-HNPs. The imaging protocol for each dataset was divided into three phases: (1) A first fluorescent image of CellMask and Phalloidin was acquired using continuous-wave (CW) laser sources, a detailed spectral channel setup is provided in Figure S8. (2) Immediately thereafter, cells were exposed to the pulsed laser for the time of one frame, at a specific laser repetition rate and pixel dwell time to achieve the desired number of $N_ {ppx}$. SHG is then acquired during this step (3) Finally, the same spot was monitored for more than \SI{20}{\min} without pulsed laser radiation to detect changes in the cell viability using Phalloidin as read-out. Precautions were taken to prevent channel crosstalk, by shifting laser wavelengths and exposure timings. The pulsed laser was set to \SI{950}{\nano\m} to tune the SHG emission to \SI{475}{\nano\m}, preventing interferences with the used dyes, while remaining close to the NIR-I biological window \cite{Weissleder_2001, Huang2022} to minimize photodamage.\\
\threesubsection{Photodamage evaluation}\\
Damage analysis was performed by identifying each cell's positions across frames using the \textit{Cellpose} library \cite{pachitariu2025cellpose} with the \textit{cpdino} model. By monitoring the Phalloidin channel, damaged cells were identified by comparing the average Phalloidin fluorescent signal of individual cells before and after irradiation. Thresholding based on the initial signal strength was used to classify damaged cells. HNPs were detected by thresholding on SHG emission only. Residual noise photons, typically present at high PMT voltages  exceeding \SI{700}{\V}, were suppressed by defining a required minimal HNP signal size of two neighboring pixels. Histograms of the detected SHG events were then computed.\\
\medskip

% data availability
\textbf{Data availability} \par % LSA doesn't specify where to exactly put this
Data supporting findings in this research are available from the corresponding author upon reasonable request.\\

% References
\printbibliography %Prints bibliography % LSA style-requirement comes here

% Acknowledgements % LSA must come here
\medskip
\textbf{Acknowledgements} \par %delete if not applicable))
Funding for this work was provided by the Deutsche Forschungsgemeinschaft (INST 190/179-1 FUGB and RTG 2900, 501879556) and Agence Nationale de la Recherche (CPJ NanoMed). We thank the iBiOs Bioimaging Facility (Osnabrück University, Germany) for access to their electron microscopy systems and Laura Kocsor's assistance in the LN preparation.\\

\textbf{Supporting Information} \par %LSA does not state where this should go 
Supporting Information is available online.\\

% Author contributions
\textbf{Author contributions}\par
M.D. and LV. conceptualized the experiments. M.D. conducted the experiments and analyzed the data. V.R., K.K. synthesized and characterized KN-HNPs. G.D. and Z.S. provided LN-HNPs. P.T. prepared biological samples and contributed in cell experiments and analysis with J.C.M. L.V., M.D., P.T and V.R. wrote the manuscript with the input from all authors. Proofreading were provided by all the authors. L.V and M.I. acquired all the funding. L.V. supervised the whole project.\\

% Conflict of Interest statements
\textbf{Conflict of Interest} \par
We have no conflicts of interest to declare.\\
\medskip

%% here comes the supplementary
%\nolinenumbers
\pagebreak
\input{supplementary_4arXiv}

\end{document}

%% file: supplementary_4arXiv.tex
% prepare a command for making supplementary
\newcommand{\supplementarysection}{%
  \setcounter{figure}{0}% Reset figure counter
  \let\oldthefigure\thefigure% Capture figure numbering scheme
  \renewcommand{\thefigure}{S\oldthefigure}% Prefix figure number with S
  \setcounter{table}{0}% Reset table counter
  \let\oldthetable\thetable% Capture figure numbering scheme
  \renewcommand{\thetable}{S\oldthetable}% Prefix figure number with S
%  \section{Supplementary section}% Set supplementary section
%  \let\oldchapter\chapter% Copy \chapter into \oldchapter
%  \renewcommand{\chapter}{% Update \chapter
%    \let\thefigure\oldthefigure% Copy \thefigure into \oldthefigure
%    \let\chapter\oldchapter% Restore original \chapter
%    \oldchapter% Call original \chapter
%  }
}

%\title{Supplementary for multiphoton imaging at the single-pulse and single-nanomarker limit using harmonic nanoparticles in living cells}
%\author{ }
%\date{December 2026}
\begin{titlepage}
   \begin{center}
   	   \Huge
       \vspace*{1cm}

       \textbf{Supplementary}

       \vspace{0.5cm}
       \vfill 
   \end{center}
\end{titlepage}

\supplementarysection

%\maketitle
%\pagebreak
\section{HNPs}

\subsection{XRD Characterization}

\begin{figure}[H]
    \centering
    \includegraphics[width=.7\linewidth]{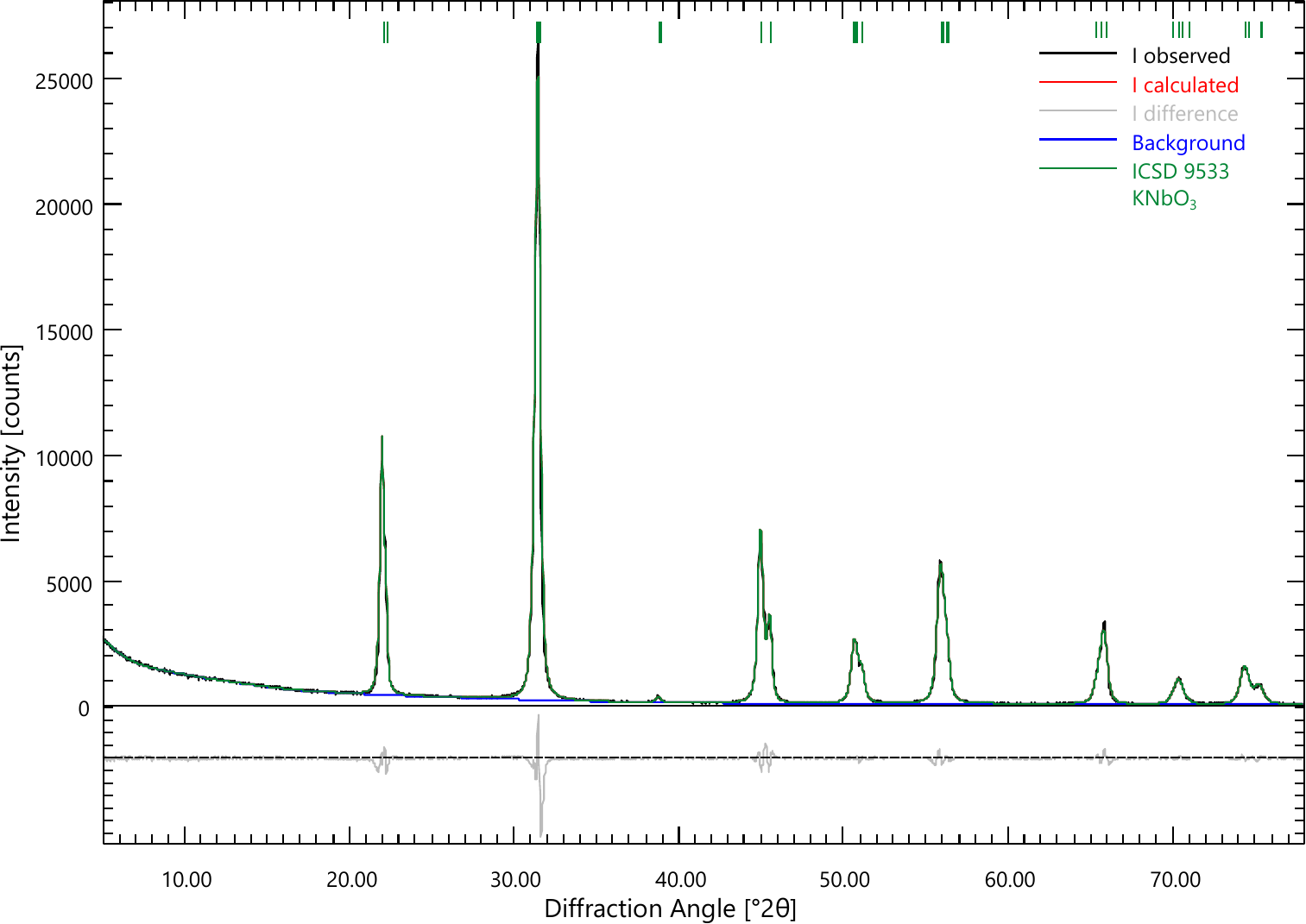}
    \caption{Rietveld refinement of the KNbO$_3$ sample showing the measured diffractogram, the calculated profile and difference curve. The structural model was taken from ICSD reference card no. 9533 (space group \textit{Amm2}, orthorhombic). The calculated averaged crystallite size is $(79.5 \pm 2.3)$ nm. Agreement factors are $R_\mathrm{wp} = 6.13$, $R_\mathrm{exp} = 3.74$, $\chi^2 = 2.69$ and GoF $= 1.64$.}
    \label{fig:XRD}
\end{figure}

\subsection{DLS size characterization}
\begin{figure}[H]
    \centering
    \includegraphics[width=.7\linewidth]{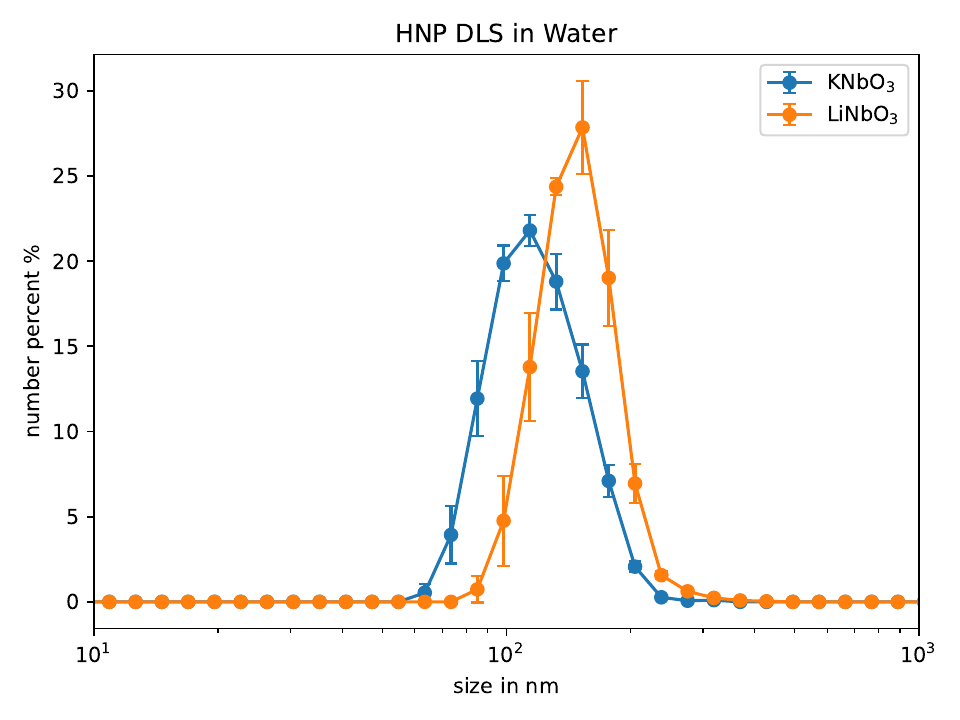}
    \caption{Hydrodynamic size measurements of the used HNP samples were carried out via DLS in water as a suspending agent. Both KN (bottom up synthesized) and LN (top down crushed) HNPs were characterized in blue and orange respectively.}
    \label{fig:DLS}
\end{figure}

All used HNPs were characterized by Dynamic light scattering (DLS) in water as a suspending agent. A small portion of HNPs were dispersed in deionized water by sonication for \SI{10}{\min} with vortexing in between. Directly afterwards, data were collected on a Zetasizer Nano (Malvern Panalytical). The results are shown in \Cref{fig:DLS}.

\subsection{Signal to noise ratios}
\begin{figure} % file locator: /media/uniusrm/STORAGE ROOM/Seafile2/LARGEfiles/alignedMeasurements/TEM-TIGER/TEM-TIGER_TIGER_Sess010725__020725/TIGER/BoxB D4 AreaN/REGg/report/islands_m=2withinerrror/island__f1
    \centering
    \includegraphics[width=.7\linewidth]{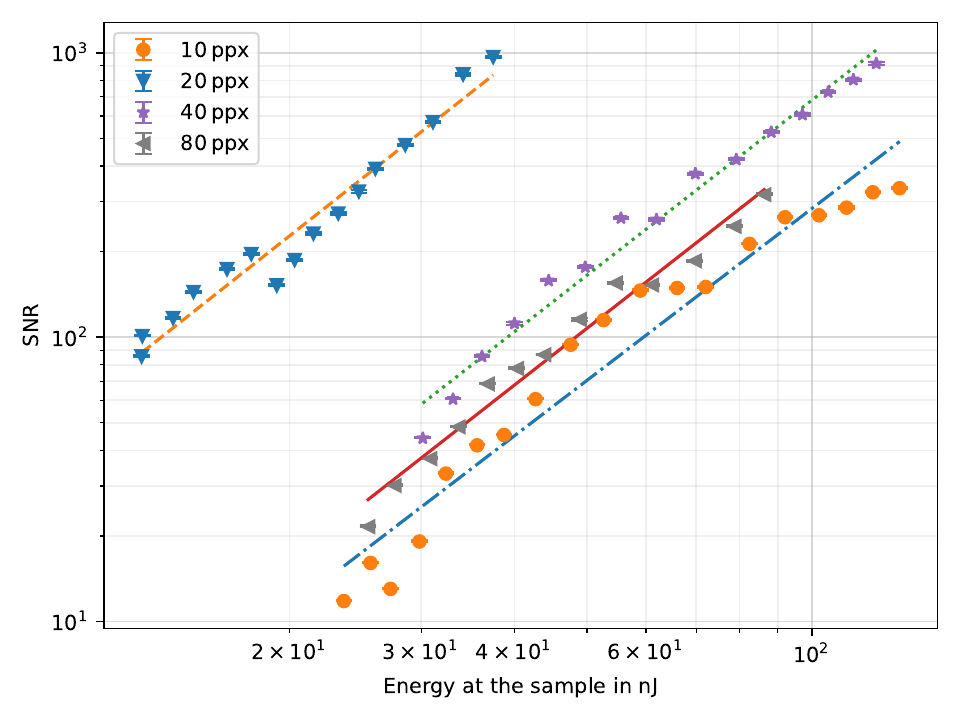} %/home/uniusrtwo/Seafile/data/RTG2900/PC II/research/nanoParticles/PulsePowerEngineering/publicationFeb2026/plt_out
    \caption{The used data (markers) in Figure 1b, for fitting (the lines) the SNR as a function of pulse energy for different \si{\ppx} parameters in log-log space.}
    \label{fig:howSNR_ppe_werefitted}
\end{figure}

In Figure 1b) the SNR were studied as a function of the pulse energy $E_p$ for different number of pulses per pixel (\si{\ppx}) illuminating the sample. In \Cref{fig:howSNR_ppe_werefitted} the corresponding data used for fitting along with the derived fits are presented on log-log scale. The derived fit parameters and the coefficient of determination of the fit ($R^2$-value) is summarized in \Cref{tab:fitHNPsDataFig1}. Equation 1 were used to fit the datasets.

\begin{table}[h]
    \centering
    \begin{tabular}{llll}
     $N_{ppx}$ in \si{\ppx} & PMT voltage & Exponent $\mu$ & $R^2$ fit quality \\ \hline
     \SI{10}{\ppx} & \SI{350}{\V} & \SI{2.007+-0.004}{} & \SI{0.95}{} \\ \hdashline
     \SI{20}{\ppx} & \SI{350}{\V} & \SI{2.075+-0.007}{} & \SI{0.96}{} \\ \hdashline
     \SI{40}{\ppx} & \SI{350}{\V} & \SI{2.045+-0.005}{} & \SI{0.98}{} \\ \hdashline
     \SI{80}{\ppx} & \SI{350}{\V} & \SI{2.055+-0.007}{} & \SI{0.98}{} \\
     \hdashline
    \end{tabular}
    \caption{This table summarizes the derived fit parameters from the fits in Figure 1b and \Cref{fig:howSNR_ppe_werefitted}.}
    \label{tab:fitHNPsDataFig1}
\end{table}
\FloatBarrier

\subsection{Correlation between transmission electron- and light microscopy}
Alignment between the transmission electron microscope (TEM) and light microscope were achieved by using FluoSphere. These beads were readily identified by their characteristic round shape in the TEM and a strong fluorescence signal in the light microscope. %An image of such fluorescent spheres in the TEM is provided in \Cref{fig:FluoSphereCLEMMED}. In grays the TEM channel is depicted while the red colors present the measured fluorescent signal.
\begin{figure}[H]
    \centering
    \includegraphics[width=0.5\linewidth]{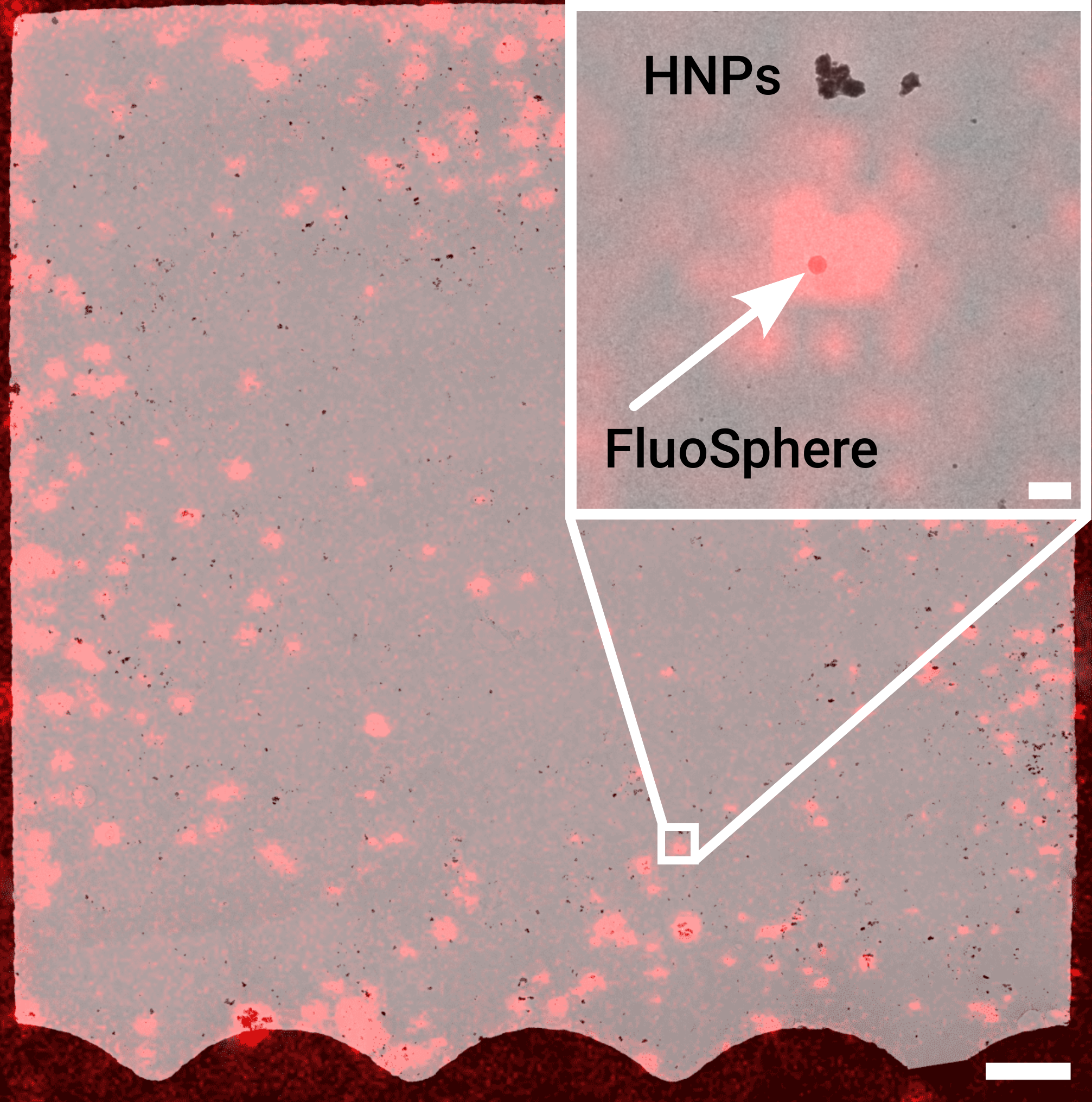} % /home/uniusrtwo/Seafile/ (26.08.2026)
    \caption{This image is depicting the correlation between the FluoSphere emission (red) and the TEM image of the same area (grays). The white arrow points towards a FluoSphere. The signal of that FluoSphere were aligned with the TEM image in the CLEM process. Next to the FluoSphere there are HNPs visible (not round shaped). Note the large diffraction limited spot (red) from the optical FluoSphere's emission relative to the much smaller \SI{100}{\nano\m} sized FluoSphere in the TEM picture. The scalebars (white, bottom right) are \SI{5}{\micro\m} in the large image and \SI{250}{\nano\m} in the smaller inset.}
    \label{fig:FluoSphereCLEMMED}
\end{figure}

\subsubsection{Single HNP optical characterization}

\begin{figure}[h] % file locator: /media/uniusrm/STORAGE ROOM/Seafile2/LARGEfiles/alignedMeasurements/TEM-TIGER/TEM-TIGER_TIGER_Sess010725__020725/TIGER/BoxB D4 AreaN/REGg/report/islands_m=2withinerrror/island__f1
    \centering
    \includegraphics[width=.7\linewidth]{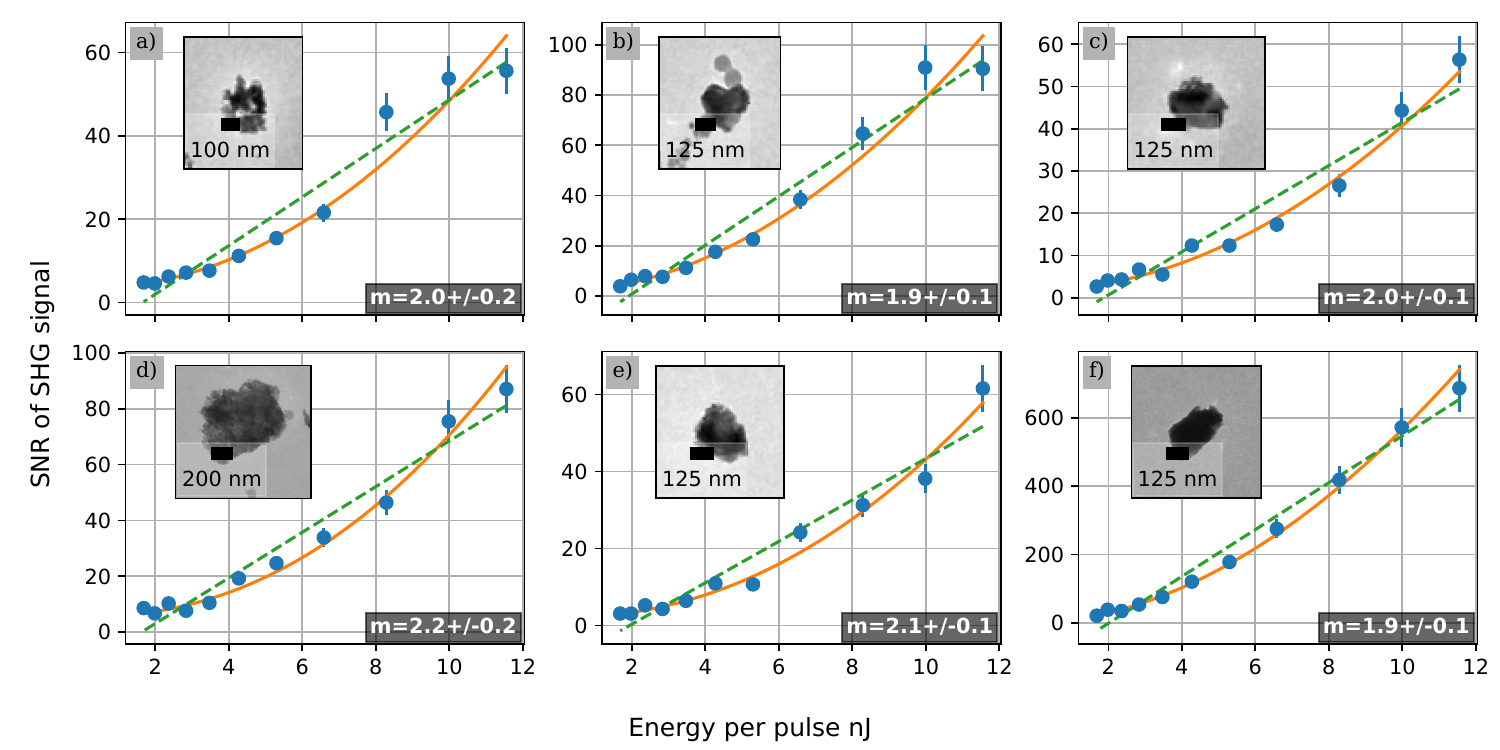} % smb://smb.uos.de/rtg2900phd/LARGEfiles/alignedMeasurements/TEM-TIGER/TEM-TIGER_TIGER_Sess010725__020725/TIGER/BoxB D4 AreaN/REGa_reworkedAnalysis2026
    \caption{The graph displays SNR scaling of the SHG signal in function of the energy per pulse emitted from individual LN HNPs depicted in the inset in each graph (TEM image). The optical measurements were done in \SI{10}{\ppx}-mode. Uncertainties on the data point were estimated based on bootstrapping methods. Each graph were fitted via linear (dashed green) and a non-linear function (solid, orange) with the exponent $m$ being the free parameter along with an offset. The resulting exponent is denoted by the black box in the lower right corner of each graph. $R^2$ values of the fits are provided by \Cref{tab:fitSgHNP}.}
    \label{fig:sgHNPsMeasurementPowerdependent}
\end{figure}
\FloatBarrier
\begin{table}[]
    \centering
    \begin{tabular}{llll}
    Graph-label in \Cref{fig:sgHNPsMeasurementPowerdependent} & Linear Fit $R^2$ & Non-Linear Fit $R^2$ & Non-Linear Exponent\\ \hline
    \textbf{a)} & \SI{0.95}{}      & \SI{0.94}{}          & \SI{2.0+-0.2}{}        \\ \hdashline
    \textbf{b)} & \SI{0.96}{}      & \SI{0.96}{}          & \SI{1.9+-0.1}{}        \\ \hdashline
    \textbf{c)} & \SI{0.94}{}      & \SI{0.99}{}          & \SI{2.0+-0.1}{}        \\ \hdashline
    \textbf{d)} & \SI{0.96}{}      & \SI{0.98}{}          & \SI{2.2+-0.2}{}        \\ \hdashline
    \textbf{e)} & \SI{0.94}{}      & \SI{0.98}{}          & \SI{2.1+-0.1}{}        \\ \hdashline
    \textbf{f)} & \SI{0.98}{}      & \SI{0.99}{}          & \SI{1.9+-0.1}{}        \\ \hdashline
    \end{tabular}
    \caption{This table displays the $R^2$ values of the linear and nonlinear fit from \Cref{fig:sgHNPsMeasurementPowerdependent}. Also the found non-linear exponent is highlighted in the right most column.}
    \label{tab:fitSgHNP}
\end{table}
\FloatBarrier

\subsection{Imaging of HNPs inside living cells}

\begin{figure}[h!] % don't delete comment: data locator: /home/uniusrtwo/Seafile/data/RTG2900/PC II/research/nanoParticles/bio_application_PPE/260716_UTOSwt/2.5ugHNPGFP/a15
    \centering
    \includegraphics[width=.7\linewidth]{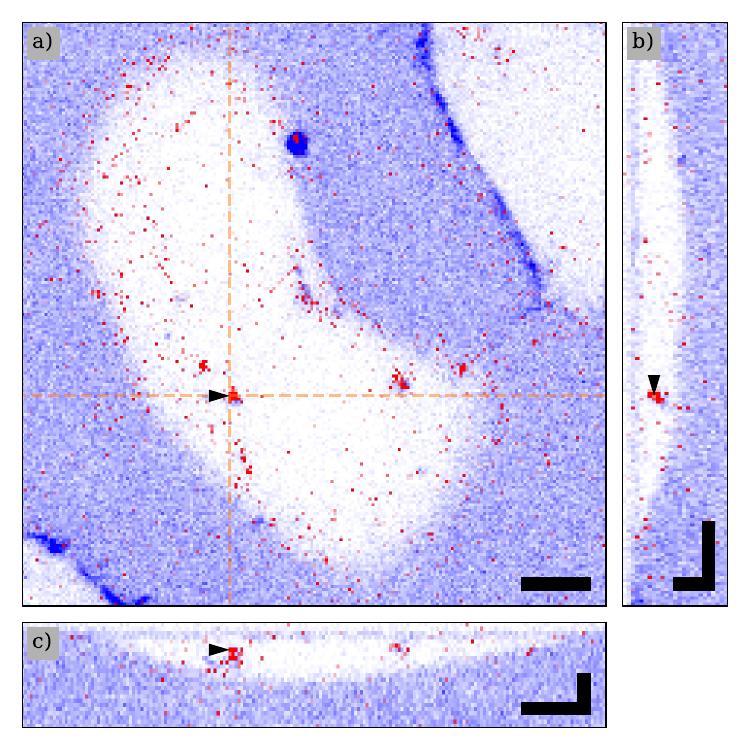}
    \caption{This figure shows 3D correlative light microscopy of GFP-coated HNPs (red) internalized in U2OS cells. The blue color shows the Phalloidin in the extracellular region. This membrane-impermeable dye enables us to visualize the extracellular space (blue) surrounding the cytosol of intact cells (white). The GFP signal (red) from internalized HNPs is visible in panel (a) at the position indicated by the black arrow. Projection cuts in the z-direction along the orange dashed lines are plotted for the y- and x-slices in the panels b) and c), respectively. The HNPs are clearly localized within the cell interior, confirming cellular uptake. All scale bars are \SI{5}{\nano\m}.}
    \label{fig:3DCutsInternalizedHNPs}
\end{figure}

\begin{figure}[h]
    \centering
    \includegraphics[width=.7\linewidth]{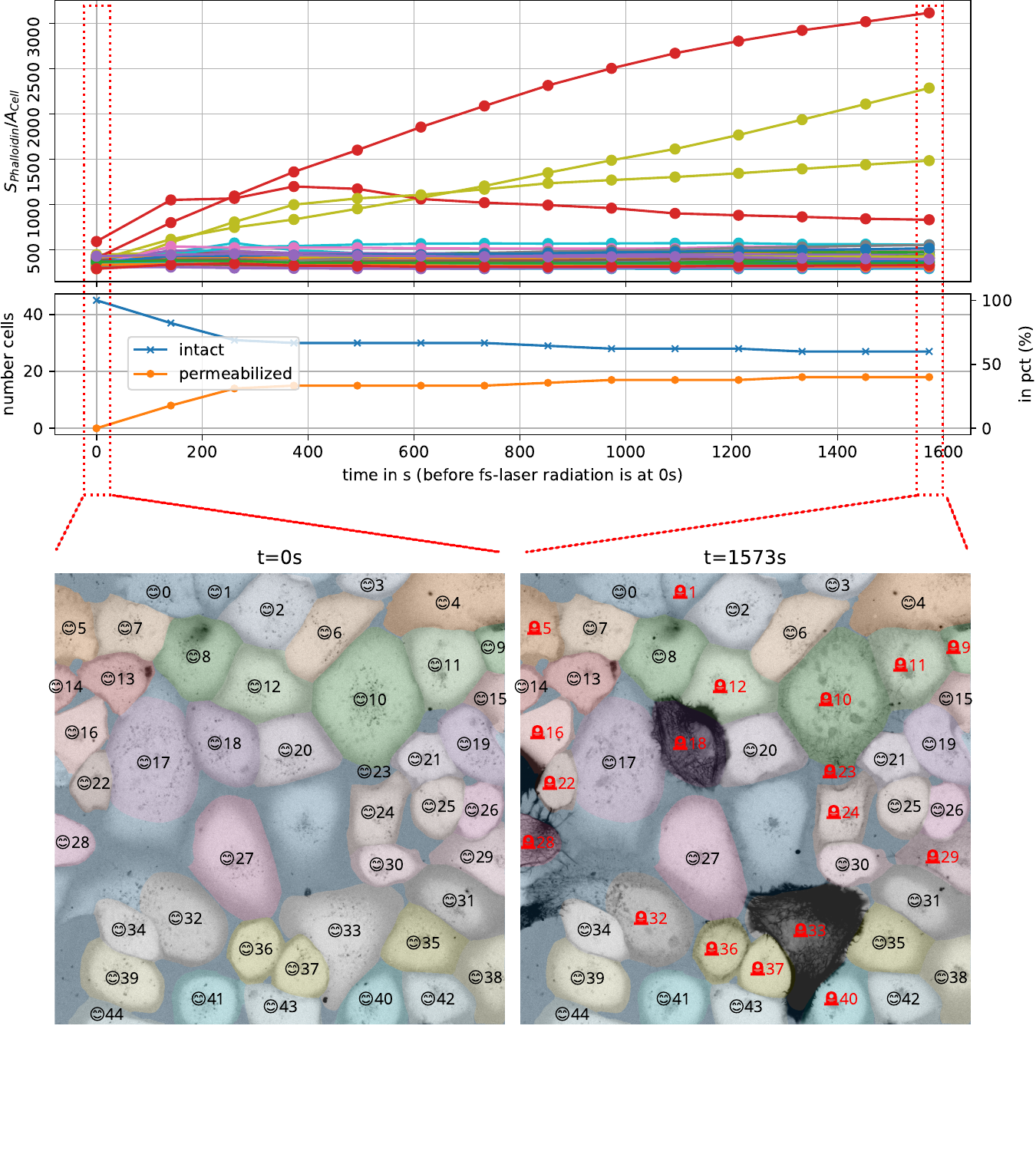}
    \caption{This figure is an excerpt from our dataset to illustrate the photodamage analysis. Here data acquired at \SI{2.6}{\nano\J} and \SI{1}{\ppx} are presented. Cells were segmented by using the CellMask membrane stain and the \textit{Cellpose} library and are color-coded visible in the bottom row of images. Each labeled cell (numbers on the cells in the bottom two images) were tracked throughout the full image dataset. A first picture of the cells is taken at time point \SI{0}{\sec} (before the pulsed laser source was on). The corresponding Phalloidin emission is shown is superposed to the color-coded segmentation of the \textit{Cellpose} library in grayscale. Then for each cell ($\text{Cell}_i$) the average Phalloidin signal intensity (S) ($\frac{1}{Area(\text{Cell}_i)}\sum_{Pixels(\text{Cell}_i)}S(Phalloidin)$) were computed. The relevant signals are plotted as a function over time in the top graph. Rise in this signal indicates a damaged cell, as Phalliodin had entered the cell cytosol. Damaged cells were identified by thresholding based on the initial signal of every cell ($i$ ) at the time point $t=0$ before the laser radiation. The last image of the series taken at $t\approx\SI{20}{\min}$, shown in the bottom right, displays a mixture of cells photo-damaged and not.}
    \label{fig:exampleDeadLiveCellDetect}
\end{figure}

\begin{figure}[h]
    \centering
    \includegraphics[width=.7\linewidth]{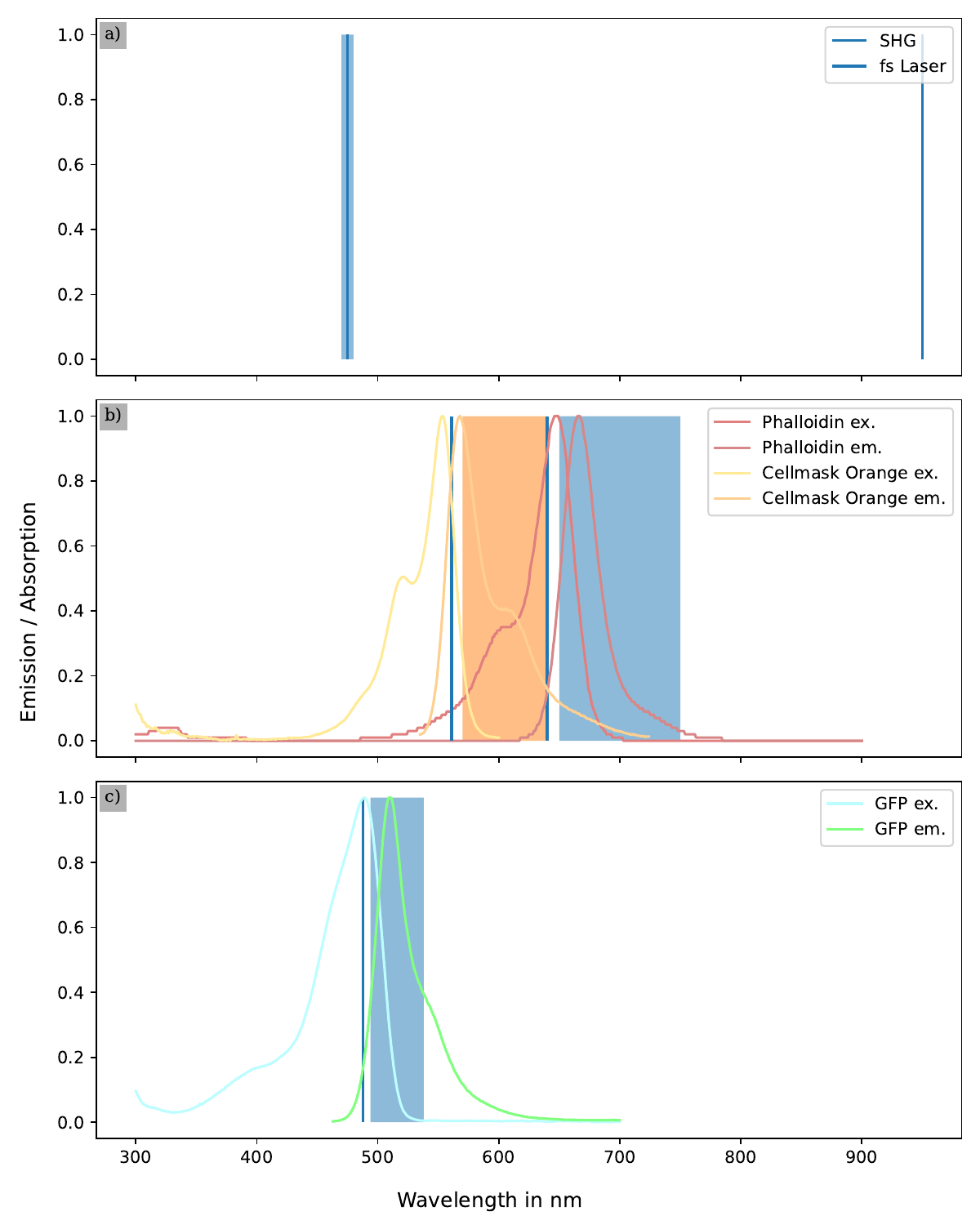}
    \caption{Spectral setup of the detectors used during experiments involving the living cell. The confocal microscope images in three detector groups (\textbf{a}) to \textbf{c})) with different optical settings. To image the SHG response in a) the detector is set at \SI{475}{\nano\m} with a bandwidth of \SI{10}{\nano\m}. During fluorescent imaging (b)), a \SI{561}{\nano\m} and \SI{640}{\nano\m} laser illuminated the sample. Here the excited fluorescence of the dyes CellMask and Phalloidin were recorded on a spectral windows of \SI{605}{\nano\m}$\pm$\SI{35}{\nano\m} and \SI{700}{\nano\m}$\pm$\SI{50}{\nano\m}. Finally, to image the GFP bound to HNP, (c)) the \SI{488}{\nano\m} CW laser is operated. The corresponding GFP-fluorescent signal was recorded at \SI{516}{\nano\m}$\pm$\SI{22}{\nano\m}.}
    \label{fig:howSpectralSetup}
\end{figure}